\documentclass[%
 reprint,
 floatfix,
 amsmath,amssymb,
 aps,
]{revtex4-2}

\usepackage{graphicx}%
\usepackage{dcolumn}%
\usepackage{bm}%

\usepackage{enumitem}
\usepackage{subfigure}
\usepackage{float}
\usepackage{color}
\usepackage{ulem}
\usepackage{amsmath}
\usepackage{physics}
\usepackage{booktabs}
\usepackage{multirow}
\begin{document}

\preprint{APS/123-QED}

\title{Auxiliary-Field Quantum Monte Carlo with Correlated Variational Trial Wave Functions: Symmetry Projection,
Benchmarks, and Analysis}

\author{Zixiang Lu}
\thanks{Part of this work was carried out while Z.L. was an intern at the Flatiron Institute.}
\affiliation{%
University of Illinois Urbana-Champaign, Champaign, IL, USA
}%
\author{Zhuboyan Guo}
\affiliation{%
University of Illinois Urbana-Champaign, Champaign, IL, USA
}%
\author{Zhi-Yu Xiao}
\affiliation{%
Institute of Physics, Chinese Academy of Sciences, P.O. Box 603, Beijing 100190, China
}%
\email{zxiaoMain@outlook.com}
\author{Shiwei Zhang}
\affiliation{%
Center  for  Computational  Quantum  Physics,  Flatiron  Institute,  New  York,  NY  10010,  USA
}%
\email{szhang@flatironinstitute.org}

\date{\today}%

\begin{abstract}
Recent developments have
enabled correlated trial wave functions (TWFs) to be stochastically implemented in auxiliary-field quantum Monte Carlo (AFQMC) without constructing an explicit determinant expansion.
We show how symmetry projection can be conveniently and efficiently incorporated as part of the sampling process.
The accuracy, size extensivity, and convergence of AFQMC with
variational auxiliary-field (VAF)
TWFs are systematically assessed. AFQMC/VAF calculations and analysis are performed across open-shell atoms, well-separated H$_2$ and H$_2$O molecular chains, HEAT and W4-MR molecules, the singlet--triplet gaps of the TS12 set, and a strongly correlated Fe$_2$S$_2$ active-space model.
The approach yields root-mean-square deviations of $0.22$ and $0.93$~mHa for the HEAT and W4-MR datasets, respectively, and essentially exact results in Fe$_2$S$_2$.
For the TS12 set, all twelve singlet--triplet gaps
computed by AFQMC/VAF with spin symmetry projection
agree with experiment within chemical accuracy, with a root-mean-square deviation of $0.55$~kcal/mol.
We investigate convergence characteristics of the algorithm,
which depend on the number of sampled paths per walker,
the imaginary-time step, system size, and correlation strength.
In addition to the systematic benchmarks,
these results provide new insight and understanding of the behavior of AFQMC/VAF and indeed AFQMC with any other correlated TWF implemented via stochastic sampling, and guidance for further applications.
\end{abstract}

\maketitle

\section{Introduction}
Predicting the electronic structure of correlated many-electron systems remains fundamentally challenging\cite{qc, qc2}. The interplay between kinetic and Coulomb interactions produces rich correlation effects that lie beyond the reach of mean-field or perturbative approaches. Although density functional theory (DFT)\cite{dft2}, coupled-cluster (CC) methods\cite{cc_cizek1966}, the density matrix renormalization group (DMRG)\cite{dmrg1},
recently emerged neural quantum states (NQS)\cite{nqs1}, and many other methods have achieved remarkable progress, no single method simultaneously delivers systematic accuracy and favorable computational cost across weakly and strongly correlated regimes. These limitations motivate the development of many-body approaches that can be improved systematically while maintaining
favorable scaling and lower computational cost.

Quantum Monte Carlo (QMC)~\cite{qmc1,qmc2,afqmc4} leverages stochastic sampling to represent the exponentially large Hilbert space. However, the fermion sign or phase problem prevents naive QMC implementations from treating many-body systems—particularly those with strongly correlated electrons—at a practical computational cost while retaining high accuracy. A common way to control this problem is to impose a constraint derived from an exact gauge condition and implemented approximately with a trial wave function (TWF). This strategy has spurred the rapid development and widespread application of auxiliary-field quantum Monte Carlo (AFQMC) \cite{afqmc1,afqmc2,afqmc3} and driven further studies of quantum many-body systems \cite{Hubbard_benchmark_2015, Hubbard_SC_HAOXU, Mario_hydrogen_chain, simons_material_2020}. Because the constraint is implemented with an approximate TWF, it introduces a residual systematic bias (the constraint bias) that depends on the quality of that TWF. Thus, a major task in the development of AFQMC is to introduce systematically improvable TWFs that capture the target many-body correlations.
With broader application of AFQMC, there has been a growing effort in this direction, with the introduction
of different forms of TWFs.

The main challenge is to capture many-body correlations in the TWF
without
incurring excessive additional computational cost and hence a loss
of AFQMC efficiency.
Typical
approaches in quantum chemistry use truncated multi-determinant expansions based on complete active spaces (CAS) \cite{afqmc_cas1,afqmc_cr2}, natural-orbital expansions \cite{afqmc_no},
selected configuration interaction (CI) references \cite{afqmc_sci,afqmc_cisd},
and more recently, coupled-cluster TWFs
implemented via expansion \cite{afqmc_cc_trial}
(or relying on quantum computers
\cite{afqmc_qc,afqmc_qc_qsci}).
These expansions can approach exactness systematically, but their cost grows exponentially or as a high-degree polynomial.  Alternatively, compact ans\"atze aim to approximate many-body correlations at lower scaling, including mean-field TWFs derived from physical insight \cite{Mario_hydrogen_chain,afqmc_ghf,afqmc5}, symmetry-restored TWFs
\cite{afqmc_symmetry, afqmc_symmetry2}, or TWFs self-consistently updated from AFQMC output \cite{afqmc_self_con,afqmc_bcs}. Despite these developments, balancing TWF quality and computational cost remains  a key challenge.

A promising new approach to address this  challenge is to sample correlated many-body
TWFs stochastically. By tethering Metropolis-sampled paths to
AFQMC walkers~\cite{constraint_release} and dynamically updating these paths
during propagation~\cite{stochastic_trial}, correlated TWFs can be used
without constructing an explicit deterministic expansion. This
allows multiple classes of TWFs that were previously inaccessible to be incorporated into AFQMC~\cite{stochastic_trial}, including
those from variational auxiliary-field (VAF) quantum Monte Carlo (VAFQMC),
CCSD, DMRG, NQS, etc.

While initial studies~\cite{stochastic_trial,afqmc_nnqs} established the feasibility of implementing many-body TWFs in AFQMC, their accuracy and convergence across different systems remain to be assessed systematically. In particular, it is important to understand how sampling requirements change with system size and correlation strength, and how reliably newly developed many-body TWFs improve upon conventional choices. These questions are essential for extending the approach beyond proof-of-principle calculations. Here, we focus on VAF TWFs~\cite{vafqmc_sorella,vafqmc_ryan,vafqmc_yixiao},
in which many-body correlations are introduced via auxiliary fields. The VAF
form offers a flexible description of many-body correlations that can be sampled directly in the same space used by AFQMC, making it a natural TWF for this investigation.
Many of the algorithmic insights will be relevant to other forms of TWFs as well.

Proper imposition of symmetry is important in many contexts in many-body calculations. In AFQMC, for example, it has been shown that symmetry projection~\cite{spin_project} and the use of TWFs with proper symmetry can improve the accuracy
significantly~\cite{afqmc_symmetry,afqmc_symmetry2,afqmc_csf}. One difficulty in implementing symmetry projection is the computational cost. We show that
the introduction of stochastic sampling provides a perfect vehicle for  overcoming this difficulty
--- the integrations involved can be combined with the
many-dimensional integration already being performed,
with little additional cost. We demonstrate this in VAFQMC, using the example of spin symmetry. The resulting VAF wave function is used in AFQMC as the TWF to fully restore spin symmetry.
With these developments and benchmarks, this work presents the case for
the combined approach of AFQMC with variationally optimized, symmetry-preserving, correlated TWFs
for
systematically improvable, accurate, and scalable calculations in quantum chemistry.

The remainder of this paper is organized as follows.
In Sec.~\ref{ssec:method-overview}
we
present the AFQMC with VAF TWFs (AFQMC/VAF) workflow, followed by the
symmetry projection extensions of VAF in Sec.~\ref{ssec:method-spin-proj}.
Then in Sec.~\ref{sec:Size_extensiveness}
we demonstrate size-consistency and extensivity, and
examine
convergence,
using well-separated H$_2$ and H$_2$O molecular chains.
In Sec.~\ref{sec:P_converge} we further study convergence and algorithmic behaviors using
a strongly correlated Fe$_2$S$_2$ active-space model.
The complementary tests performed in the above two sections help
to provide insights into
the sampling demands associated with increasing system size and
those arising from
increasing many-body correlations.
In Sec.~\ref{sec:results}
we then
benchmark the accuracy of
AFQMC/VAF
against more conventional TWFs,
in open-shell atoms and main-group molecules in the HEAT \cite{HEAT} and W4-MR \cite{W4} datasets,
and in singlet--triplet gaps of the TS12 set~\cite{ts12},
followed by a benchmark in a strongly correlated molecule, Fe$_2$S$_2$.
A summary and discussion follows in Sec.~\ref{sec:summary}.
Together, these studies provide a broader assessment of AFQMC/VAF, present new algorithmic insights, and identify directions for its further development.

\section{Methods}
\subsection{Computational Framework}
\label{ssec:method-overview}
\begin{figure*}[htbp]
    \centering
    \includegraphics[width=\linewidth]{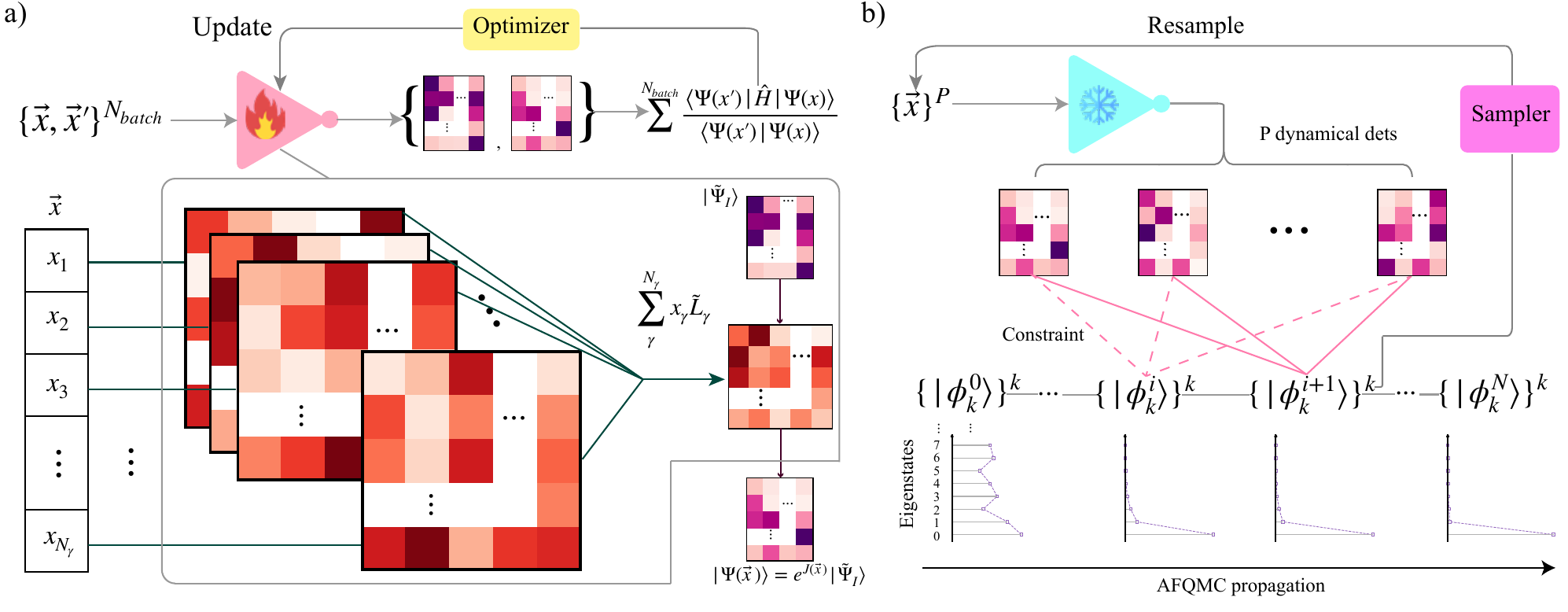}
    \caption{
    \textbf{Computational framework.}\footnote{Flame and ice icons in this figure were obtained from Flaticon.com.}
    \textbf{(a)} Variational optimization of the VAF TWF. A batch of sampled auxiliary-field configurations $\{\vec{x},\vec{x}'\}_{N_{\text{batch}}}$ is used to stochastically evaluate the energy and its gradients, and all variational parameters of the correlated ansatz are updated by the optimizer.
    Zoom-in: the VAF TWF is constructed as a product of exponential one-body propagators, $e^J(\vec{x})$, applied successively to an optimizable reference determinant $|\tilde{\Psi}_I\rangle$, or a linear combination of determinants.
    \textbf{(b)} Use of the optimized VAF TWF in AFQMC to define the constraint. A two-stage ``leap-frog" update is applied for constrained AFQMC propagation. For a walker $|\phi^i_k\rangle$, Metropolis sampling generates $P$ sampled paths $\vec{x}$, giving $P$ sampled determinants (``$P$ dynamical dets" in the figure). These determinants provide a stochastic representation of the full optimized TWF $|\Psi_T\rangle$ for the constraint that propagates $|\phi^i_k\rangle \rightarrow |\phi^{i+1}_k\rangle$. The representation is walker-dependent: different walkers carry different sets of $P$ sampled determinants. After the walker is propagated, its sampled paths are resampled for the next update, so the sampled determinants co-evolve with the walker. Iterating and mixing these two stages of updates implements AFQMC projection with the constraint defined by $|\Psi_T\rangle$; excited-state components in the ensemble of walkers are progressively suppressed, and the projected walkers converge toward the ground state.
    }
    \label{fig:sketch}
\end{figure*}
We first outline the workflow of AFQMC/VAF used in this work, as presented in Fig.~\ref{fig:sketch}. Our procedure has two stages (VAFQMC optimization stage and AFQMC projection stage): we first optimize a VAF ansatz, freeze it as the VAF TWF, and then use it
to define the constraint in
an AFQMC calculation that follows.

The VAF ansatz we employ is a single-layer construction based on auxiliary fields~\cite{vafqmc_yixiao, vafqmc_sorella, vafqmc_ryan}, which can be effectively sampled
to describe explicit electronic correlations. Formally, the VAF ansatz is written as an integral over auxiliary fields,
\begin{align}
|\Psi_\theta\rangle
&= \int \prod_{\gamma} \frac{dx_\gamma}{\sqrt{2\pi}}\,
   e^{-\frac{1}{2}x_\gamma^2}\;
   \hat U_\theta(x)\, |\tilde{\Psi}_I\rangle ,
   \label{eq:vafqmc_ansatz} \\
\hat U_\theta(x)
&= e^{-\tilde T_1(\theta)}\,
   e^{\sum^\Gamma_{\gamma=1} x_\gamma \tilde L_\gamma(\theta)}\,
   e^{-\tilde T_0(\theta)} .
   \label{eq:vafqmc_propagator}
\end{align}
Here \( |\tilde{\Psi}_I\rangle \) is the reference state of the VAF ansatz; it can be either one Slater determinant or a parameterized linear combination of Slater determinants, and it is distinct from the initial state used to initialize the AFQMC walker ensemble. Most calculations in this work use a single reference determinant, while the multi-reference form is used for the Fe$_2$S$_2$ local-spin calculation described below.
All operator blocks \( \tilde T_0(\theta), \tilde T_1(\theta), \tilde L_\gamma(\theta) \) carry variational parameters. Although the formal ansatz in Eqs.~(1)–(2) contains both one- and two-body operators, in Fig.~\ref{fig:sketch}(a) we depict only the auxiliary-field channels \( \{x_\gamma, \tilde L_\gamma\} \). Integration over all these channels constitutes the many-body correlation of the ansatz, analogous to the Jastrow factor in a Slater-Jastrow wave function, but more expressive because the effective two-body operator generated by the auxiliary fields is not restricted to a density-density form. The one-body terms \( \tilde T_0 \) and \( \tilde T_1 \) are absorbed into the surrounding linear transformations of the determinant in practice and are omitted from the schematic for clarity.

We use
\(\Gamma\)
to denote
the number of auxiliary-field channels in the variational ansatz,
 i.e., the index $\gamma$ runs from $1$ to $\Gamma$.
 The single-layer form used here applies Eq.~\eqref{eq:vafqmc_propagator} once.
Once \(|\Psi_T\rangle\) is optimized and fixed, \(P\) is the number of sampled paths per walker used to represent it during AFQMC projection; each sampled path generates one sampled determinant.
In this work, \(\Gamma\) is capped at 100 with one layer, while \(P\) is varied independently. Unless otherwise specified in the corresponding section, all VAFQMC and AFQMC calculations in this work use the default hyperparameters listed in Sec.~S3 (Table~S2) of the Supporting Information. System-specific and benchmark-specific deviations are stated explicitly where the corresponding calculations are described.

In the VAFQMC optimization stage, we optimize \(|\Psi_\theta\rangle\) by Monte Carlo sampling pairs of field configurations \((x,x')\) and minimizing the stochastic energy with a soft sign penalty.
(We refer the reader to Ref.~\cite{vafqmc_yixiao} for
more details of VAF in molecular systems,
and to Refs.~\cite{vafqmc_sorella,vafqmc_ryan} for model systems and further developments.)
This stage yields a correlated TWF \(|\Psi_T\rangle\) that is represented stochastically in the same auxiliary-field space used by AFQMC.
In this work we use a distributed multi-GPU
framework using JAX~\cite{jax}. Monte Carlo sampling is distributed across
devices, and the sampled quantities are combined for energy and gradient
evaluation.

Once the variational parameters have converged, they are frozen, and the optimized VAF TWF \(|\Psi_T\rangle\) is used for the AFQMC projection stage.
In the second AFQMC projection stage (Fig.~\ref{fig:sketch}(b)), the optimized VAF TWF \(|\Psi_T\rangle\) supplies the constraint and the importance function for an ensemble of AFQMC walkers \(|\phi_k^{(i)}\rangle\), each a Slater determinant sampled and propagated by the importance-sampled branching random walk (BRW).
As mentioned, the optimized TWF remains fixed during projection; only its sampled paths are dynamically updated.
Each walker carries its own set of Metropolis-sampled paths and hence its own sampled determinants. The walker weights and the TWF-defined constraint are determined by overlap ratios between these walker-dependent sampled determinants and the corresponding walker. Thus, by estimating such overlap ratios dynamically along the AFQMC propagation, we obtain a stochastic implementation of the constraint determined by the VAF TWF, avoiding a costly deterministic expansion.
During the projection stage, the two-stage leap-frog update advances both the AFQMC walkers and their sampled paths, providing a stochastic estimate of the overlap ratios. For a walker state $|\phi_k^i\rangle$ at imaginary-time step $i$, the overlap ratio is defined as
\[
\frac{\langle \Psi_T | \phi_k^{i+1} \rangle}{\langle \Psi_T | \phi_k^{i} \rangle},
\]
and, based on this ratio, we define the constraint from \(|\Psi_T\rangle\) and implement the phaseless approximation as in conventional phaseless AFQMC (ph-AFQMC) \cite{afqmc3}. Because \(|\Psi_T\rangle\) was optimized and is represented stochastically in auxiliary-field space, the required overlaps can be evaluated using the same machinery as in the variational stage. For a more detailed
theoretical exposition and further discussions on
implementation of AFQMC/VAF, we
refer the reader to the original paper \cite{stochastic_trial}. The AFQMC projection provides the final estimate, while the optimized TWF supplies the sign or phase information used to constrain the random walk.

In AFQMC, the energies are usually evaluated with the mixed estimator~\cite{afqmc4}. For expectation values of observables that do not commute with the Hamiltonian, the mixed estimator is biased, and back-propagation~\cite{afqmc2,motta_backprop_2017} is needed. In this work we compute mostly total energies by AFQMC/VAF, using the mixed estimator. In the study of Fe$_2$S$_2$, we also compute several spin observables and correlation functions.
For $\langle \hat S^2\rangle$ the mixed estimator is optimal as $\hat S^2$ commutes with the Hamiltonian. For the others, we use the mixed estimator as well. This is primarily for convenience but is reasonable for two reasons: the VAF TWF is quite good already so the bias from the mixed estimate is reduced; the results are used only semi-quantitatively to gauge the degree of spin symmetry breaking and spin correlation.

Although the framework described in this section accommodates a broad class of stochastically sampled TWFs, its practical accuracy and cost depend on both the TWF and its sampling. Here, we focus on VAF TWFs
and examine convergence with respect to
AFQMC run parameters, including time step $\Delta\tau$ and the number of sampled paths per walker, $P$, as well as  size consistency and size extensivity.
Throughout, VAFQMC refers to the variational calculations, VAF to the optimized TWF, and AFQMC/VAF to the subsequent AFQMC projection using that TWF.

\subsection{Symmetry projection in VAF}
\label{ssec:method-spin-proj}

As mentioned in the Introduction, the use of Monte Carlo sampling allows for a convenient and efficient way to impose symmetry projections in the many-body wave function. In this section, we describe how this can be done using spin projection as a concrete example. The implementation is tested and applied in the calculations of the spin singlet--triplet gaps in Sec.~\ref{sec:ts12}. A simple illustration using explicit symmetry restoration is also given in
Sec.~\ref{sec:fe2s2_results}.

Spin projection fits naturally into the framework of VAF, or for that matter, AFQMC.
For a fixed auxiliary-field configuration $x$, the operator $\hat U_\theta(x)$ in Eq.~\eqref{eq:vafqmc_propagator} produces a Slater determinant from $|\tilde{\Psi}_I\rangle$.
A spin rotation applies the same $2\times2$ SU(2) matrix to every occupied spin orbital and is itself a one-body operator, so it maps this determinant to another Slater determinant.
More explicitly,  we can write a spin-projected TWF as
\begin{align}
|\Psi^{S,M_S}_\theta\rangle &= \hat{\mathcal P}_{S,M_S}\,|\Psi_\theta\rangle, \label{eq:spin_projected_trial}\\
\hat{\mathcal P}_{S,M_S} &= \frac{2S+1}{8\pi^2}\int {\rm d}\Omega\;
   D^{S*}_{M_SM_S}(\Omega)\,\hat R(\Omega),
   \label{eq:spin_projector}
\end{align}
where $\hat R(\Omega)=e^{-i\alpha\hat S_z}e^{-i\beta\hat S_y}e^{-i\chi\hat S_z}$ is a one-body spin rotation operator with Euler angles $\Omega=(\alpha,\beta,\chi)$, ${\rm d}\Omega=\sin\beta\,{\rm d}\alpha\,{\rm d}\beta\,{\rm d}\chi$, and $D^{S}_{M_SM_S}(\Omega)$ is the corresponding Wigner matrix element.

We can therefore treat the rotation variables $\Omega$ as an additional, parameter-free set of stochastic variables sampled together with $x$, with the Wigner factor supplying the corresponding Monte Carlo weight.
Expectation values and their gradients are evaluated as weighted averages over these rotated determinants using the same machinery as in unprojected VAF. The spin projector itself introduces no variational parameters.
Similar procedures can be applied to other symmetries, as long as the
symmetry projection can be written in the form of a general integral over one-body operators. Contrary to an explicit treatment, in which the number of quadrature points would multiply between different symmetries,
the dimensionality of the Monte Carlo integration simply grows
additively, and is in any case relatively small compared to the integration over auxiliary fields. This approach thus allows the imposition of symmetry projection with almost no extra cost.
(Concurrently with preparing this manuscript, Li et al.\ (in preparation) reported another way to implement spin projection in VAF.)

\subsection{Size Consistency and Extensivity}
\label{sec:Size_extensiveness}

The AFQMC/VAF approach is size-consistent and size-extensive if the VAF TWF satisfies these conditions.
This is straightforward to see, since each application of
the AFQMC projection maintains the properties of $e^{-\Delta \tau \hat H}$, {\it provided\/} that the Trotter decomposition does not introduce errors which violate the conditions.
For many systems, the Trotter error for a fixed $\Delta\tau$ grows with system size.
Thus, such
analysis of
algorithm properties should be performed
with the Trotter error removed,
i.e., after computations at each system or size have been
properly extrapolated to the $\Delta\tau\to0$ limit.

Here we discuss size consistency
and size extensivity following this principle.

For two noninteracting subsystems $A$ and $B$, size consistency requires
\begin{equation}
    E_{A+B}=E_A+E_B.
\end{equation}
Size extensivity requires that,
for a bulk system of size $N$ (for example modeled by a supercell),
the systematic error $\Delta E_N/N$
does not grow with system size $N$.
For a collection of identical noninteracting molecules, both of these imply
an energy proportional to the number of molecules.
We demonstrate
this behavior numerically using chains of well-separated
H$_2$ and H$_2$O molecules in the STO-6G basis.  The intermolecular separation
is chosen such that interactions between different molecules are negligible.

\begin{figure}[htbp]
    \centering
    \includegraphics[width=\linewidth]{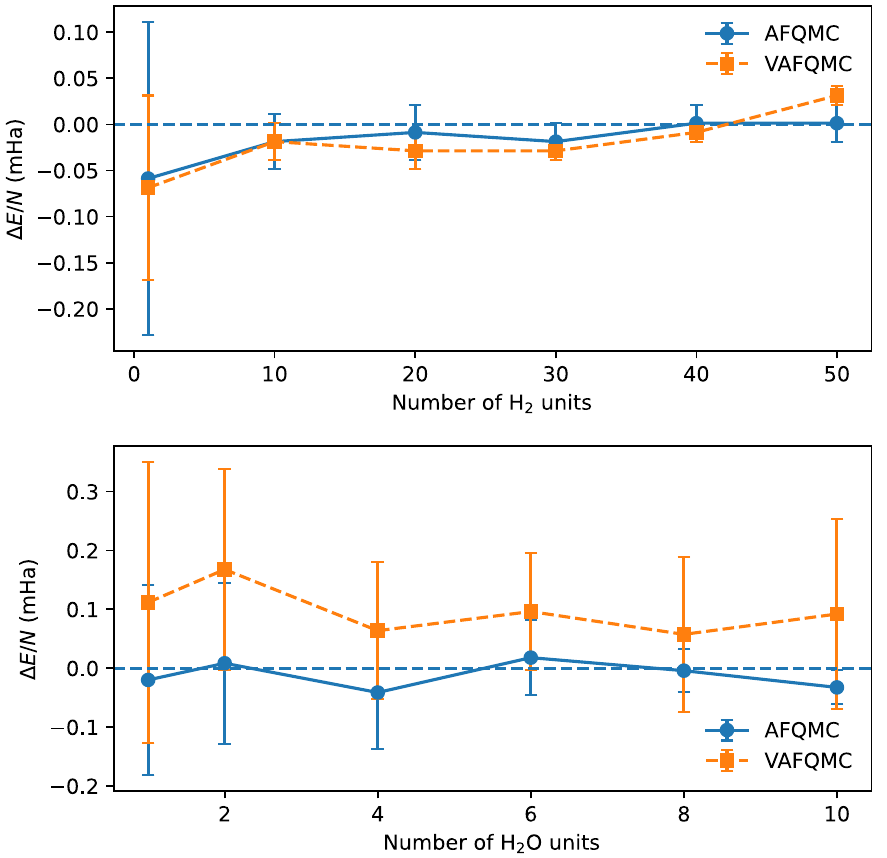}
    \caption{Deviation of the energy per molecule from the FCI reference,
    $\Delta E/N = E/N - E_{\mathrm{FCI}}$, for (top) H$_2$ chains and
    (bottom) H$_2$O chains as a function of system size.  The AFQMC/VAF
    results used $P=40$ sampled paths per walker
    and  have been extrapolated to $\Delta\tau\to0$.
    VAF variational energies
    are also shown.  Error bars denote the statistical uncertainty, and the
    dashed horizontal line indicates zero deviation from the FCI reference.
    }
    \label{fig:molecule_chains}
\end{figure}

Figure~\ref{fig:molecule_chains} plots the deviation of the energy per molecule
from the single-molecule FCI reference as a function of the number of molecules,
with H$_2$ chains in the top panel and H$_2$O chains in the bottom panel.
Both VAF and AFQMC/VAF energies are shown, with error bars indicating
statistical uncertainties. All AFQMC/VAF calculations in this chain test use
$P=40$ sampled paths per walker for the stochastic representation of the VAF.
This is a conservative choice and is a more stringent test than necessary for size extensivity,
since the sampling requirement is allowed to grow with system size.
We further study convergence with respect to
$P$, and its interplay with finite $\Delta\tau$, separately below.
 Both the VAF and AFQMC/VAF energies per
molecule remain approximately constant as the chain grows and agree closely
with the FCI reference, providing numerical evidence of size consistency and size extensivity
for the systems and sizes tested here.

\subsection{Convergence with sampled VAF paths, $P$}
\label{sec:P_converge}

In Ref.~\cite{stochastic_trial}, the fidelity of the sampling process in AFQMC/VAF was studied in N$_2$ at a stretched bond length. Here we investigate more systematically the convergence with respect to $P$,
the number of sampled paths per walker used to represent the VAF in AFQMC. We do so with two examples, an open-shell atom, and a transition-metal molecule with significant many-body correlations.
These examples illustrate different types of correlated systems and the demand and issues
for accurate stochastic representation of the TWF in the context of AFQMC.
  Here we
focus on energy convergence with respect to $P$; detailed results for the two systems,
small atoms and Fe$_2$S$_2$, are presented later in
Secs.~\ref{sec:small_atoms} and \ref{sec:fe2s2_results}, respectively.

\begin{figure}[htbp]
    \centering
    \includegraphics[width=\linewidth]{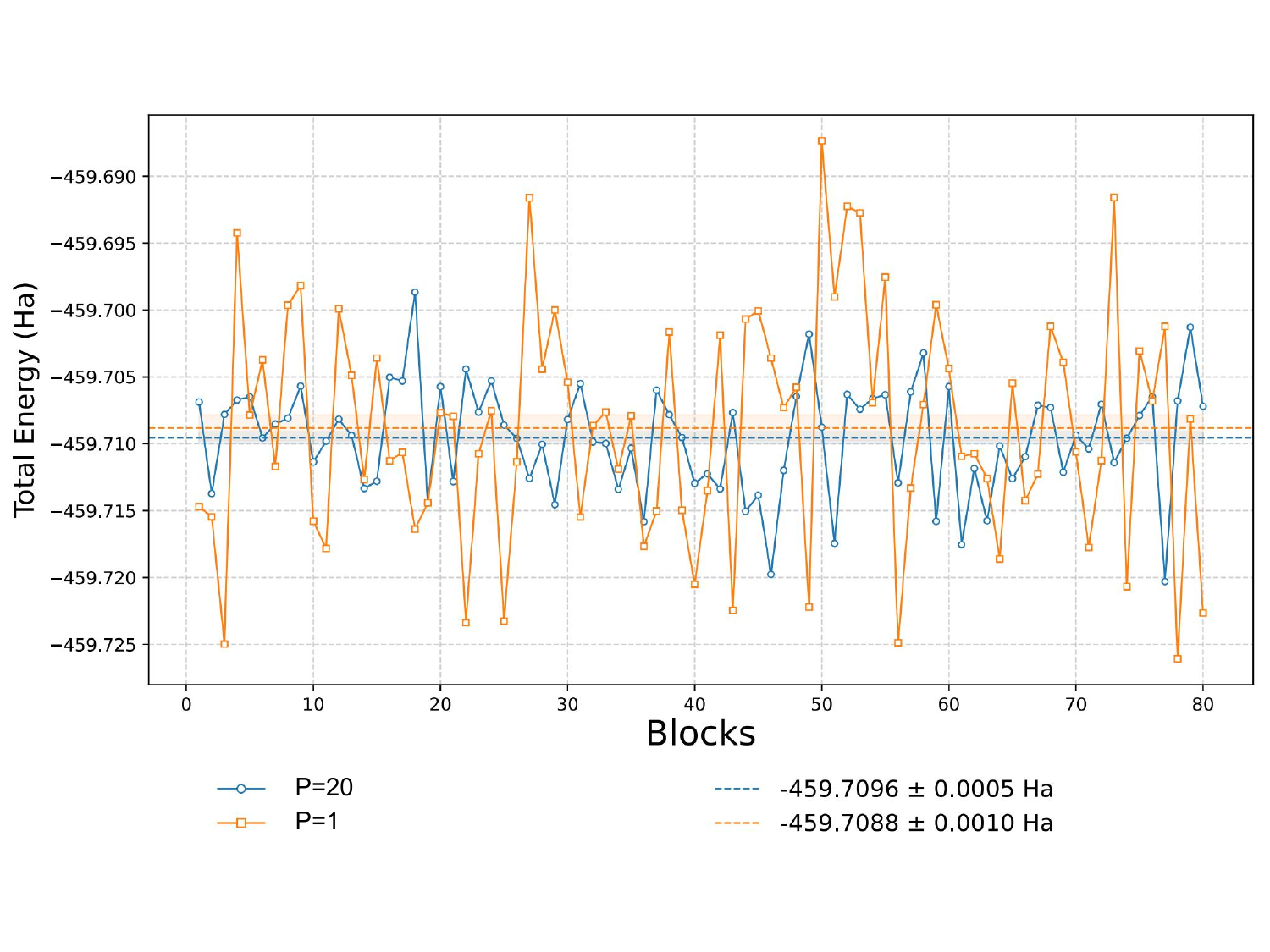}
    \caption{%
    AFQMC block-averaged total energies for the Cl atom using the same VAF TWF,
    with different numbers of sampled paths per walker: $P=20$ (blue) and $P=1$
    (orange). Each marker represents one estimation block after equilibration;
    dashed lines denote the sample means, and the legend reports the mean plus
    or minus one standard error.
Even a single  sampled path,
analogous to a dynamically updated single-determinant TWF, achieves chemical
accuracy.
    }
    \label{fig:afqmc_compare}
\end{figure}

Figure~\ref{fig:afqmc_compare} illustrates the effect of $P$
for the Cl atom, comparing block-averaged energies obtained with the same
optimized VAF TWF using $P=1$ (orange) and $P=20$ (blue).  Each point
represents one block after equilibration, and the dashed lines indicate the
corresponding mean energies.  The $P=1$ calculation exhibits larger
block-to-block fluctuations, but the two means agree within their statistical
uncertainties.
Thus, in this relatively weakly
correlated case, the observable difference between the two calculations is only the
statistical precision, with no statistically resolved systematic energy shift
upon increasing $P$.
With the same 80 blocks, the uncertainty is approximately $1$~mHa for $P=1$ and $0.5$~mHa for $P=20$. In this case the latter is significantly less efficient computationally,
as it incurs approximately $20\times$ more
computational cost for only a $2\times$ reduction in
the statistical error. It is therefore valuable to
use pilot studies to explore the optimal parameter configurations before production runs. We further discuss the interplay between $P$ and
other parameters below.

It is striking that a
single dynamically updated sampled path already supplies
sufficient TWF information for the constraint.
As shown below in Sec.~\ref{sec:small_atoms}, this holds for all the small atoms tested:
even $P=1$
AFQMC/VAF  clearly improves upon AFQMC/HF in open-shell atoms
and gives accurate energies. Thus AFQMC/VAF provides a fix to the open-shell problem at essentially the same cost as AFQMC/HF.

\begin{figure}[htbp]
    \centering
    \includegraphics[width=\linewidth]{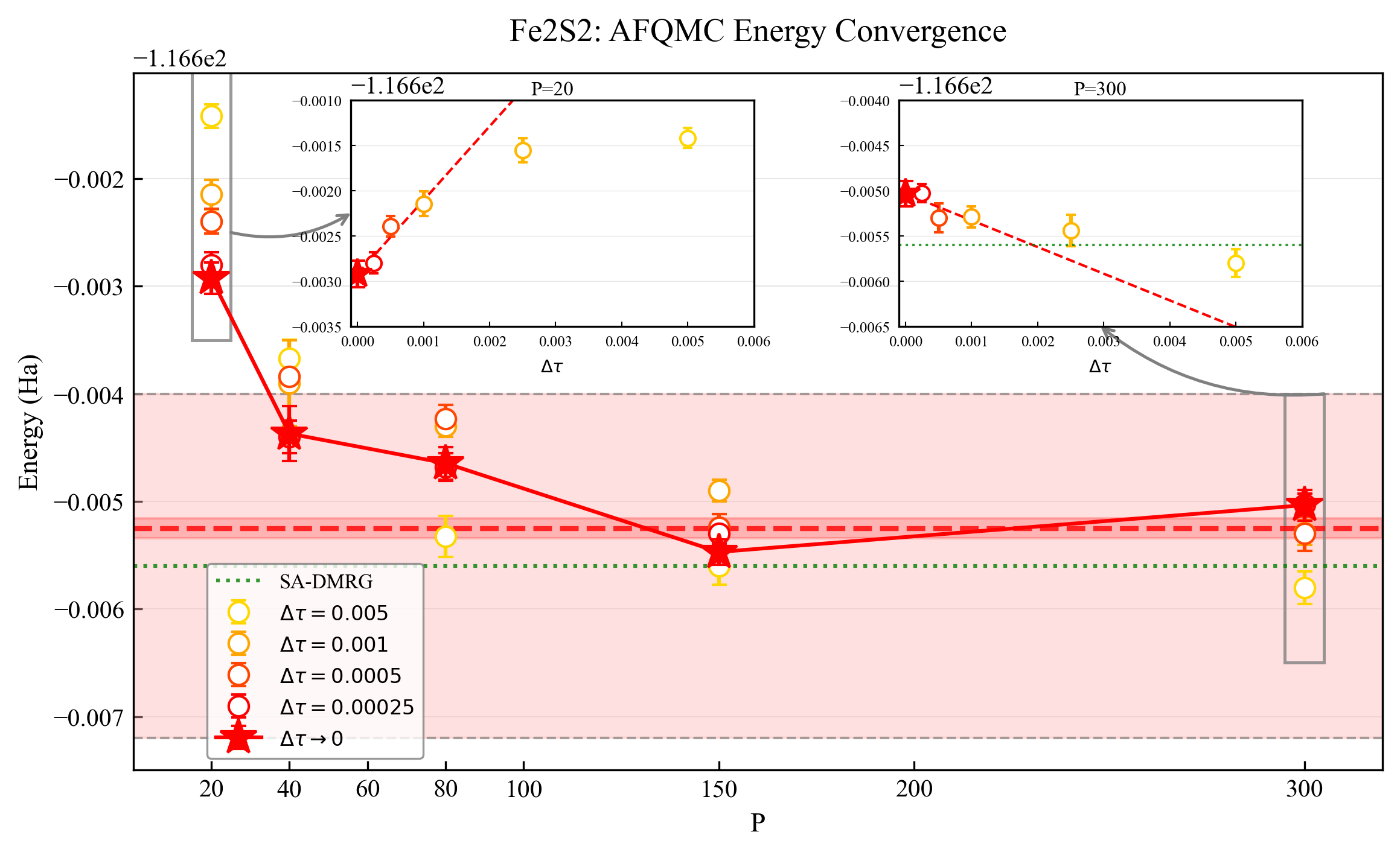}
    \caption{
    Convergence of the AFQMC/VAF
    total energy in
    the strongly correlated
    active-space model of the
    $[\mathrm{Fe}_2\mathrm{S}_2(\mathrm{SCH}_3)_4]^{2-}$,
    with respect
    to the number of sampled paths per walker, $P$.
    Red stars denote the
    $\Delta\tau\to0$ estimates at each
    $P$, while other symbols are data points from finite $\Delta\tau$ runs. The red dashed line is
    the arithmetic mean of the
    $\Delta\tau\to0$ energies at the two largest sampled $P$ values,
    which is in very good agreement with the SA-DMRG reference \cite{fe_s_broken_symmetry} (green dotted line).
     The shaded region marks the chemical-accuracy window
    of $\pm1$~kcal/mol ($\pm1.6$~mHa).  Error bars denote statistical uncertainties.
    }
    \label{fig:fe2s2_p_convergence}
\end{figure}

In contrast to the small atoms, the Fe$_2$S$_2$ system considered here is a
strongly correlated active-space model and shows
different
sampling behavior, as illustrated in Fig.~\ref{fig:fe2s2_p_convergence}.
At finite $P$, a residual bias is seen in the computed total energy. The bias decreases quickly
with $P$, and is below 1\,mHa when $P$ reaches 40. However, at $P=20$, there is a bias of almost 2\,mHa, which has not been observed in less strongly correlated systems.
A secondary effect is the Trotter error, whose
effect is entangled with the bias from
finite $P$. We further discuss their interplay in the next section.
These results illustrate that the stochastic sampling of the TWF, which
can lead to significant enhancement in the accuracy of AFQMC by allowing more correlated TWFs, does introduce additional complexity. Convergence with respect to sampling parameters should be checked and optimization considered
before choosing the settings for production calculations.

\subsection{Interplay between the VAF sampling and
time-step size in AFQMC}
\label{sec:Pvst}

\begin{figure}[htbp]
    \centering
    \includegraphics[width=\linewidth]{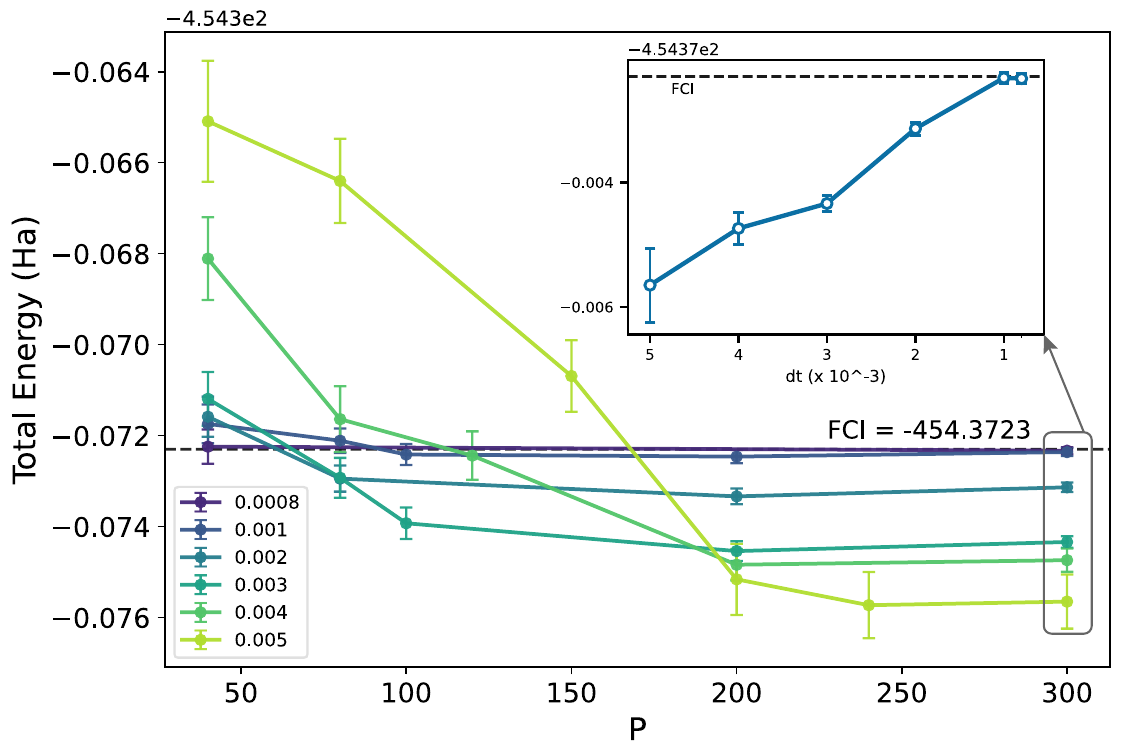}
    \caption{Convergence
    in the chain of six well-separated water
    molecules
    in Fig.~\ref{fig:molecule_chains}.  The AFQMC/VAF
    total energy is shown as a function of the number of sampled paths per walker, $P$, used to represent the VAF, for
    different propagation time step sizes $\Delta\tau$ in AFQMC/VAF.  The dashed horizontal line
    denotes the exact result from FCI.
    The inset shows the
    energy as a function of $\Delta\tau$ at
    $P=300$.
    }
    \label{fig:trotter}
\end{figure}

As we have seen in Fe$_2$S$_2$ in Fig.~\ref{fig:fe2s2_p_convergence},
the Trotter error exhibits different behavior
when the VAF is under-sampled versus
when a sufficiently large $P$ (at convergence) is used.  Figure~\ref{fig:trotter} shows the
dependence on $\Delta\tau$ and $P$ for the six-H$_2$O chain included in
Fig.~\ref{fig:molecule_chains}. The main panel plots the total energy versus
$P$ for different time step sizes, while the inset shows the time-step dependence
at $P=300$.
The dashed horizontal line marks the expected correct answer: the full-chain FCI value, which equals six
times the single-molecule FCI energy. For an isolated H$_2$O molecule (not shown),
$\Delta\tau=0.005$ and $P=40$ already yield a well-converged AFQMC result.  The
six-molecule chain instead requires a substantially smaller time step,
approximately $\Delta\tau=0.0008$.
This is a kind of artifact  arising from how the particular test was conducted. As mentioned earlier, for an extended system, the Trotter error often does grow with system size, which is consistent with the need
to reduce $\Delta\tau$ as $N$ is increased here.
However, in this particular case, the different
H$_2$O molecules are essentially not interacting,
so we would not expect the Trotter error to grow.
Indeed, if we treat the system by fragments, i.e.,
writing the propagators in VAF and in AFQMC
in a product form over the auxiliary fields of each molecule, the updates will factorize into
$N$ segments resembling consecutive updates over
$N$ molecules, which will yield the same Trotter
error as in a single molecule. In these tests,
we performed all updates simultaneously, which effectively results in bigger time steps, hence the
observed larger Trotter error.

A second important observation from Fig.~\ref{fig:trotter}, and also
Fig.~\ref{fig:fe2s2_p_convergence}, is that
smaller time steps require fewer sampled paths to converge.
Since the sampling algorithm involves
a ``leap-frog'' scheme~\cite{stochastic_trial},
 alternating
updates of walkers and sampled paths,
the interplay is not surprising.
Depending on how far we attempt to move the random walkers in AFQMC, the requirement on the
statistical accuracy of the sampled TWF, the fidelity of the sign/phase,
can vary. In particular, the paths are tethered to
$|\phi_k^i\rangle$ in the update from
$|\phi_k^i\rangle \rightarrow |\phi_k^{i+1}\rangle$,
 and are refreshed only after the
walker has advanced.  At finite $\Delta\tau$, this time lag can become more
pronounced in larger systems, making the sampled paths less effective for importance
sampling and increasing the statistical error at fixed $P$.
It is thus important to test $\Delta\tau$ and $P$ jointly to determine optimal run parameters.
In the future, it will be useful to further study how best to mix the BRW and Metropolis stages, instead of alternating them, to maximize efficiency.

\section{Results}
\label{sec:results}
\subsection{Benchmark in
Small Atoms}
\label{sec:small_atoms}

\begin{figure}[htbp]
    \centering
    \includegraphics[width=\linewidth]{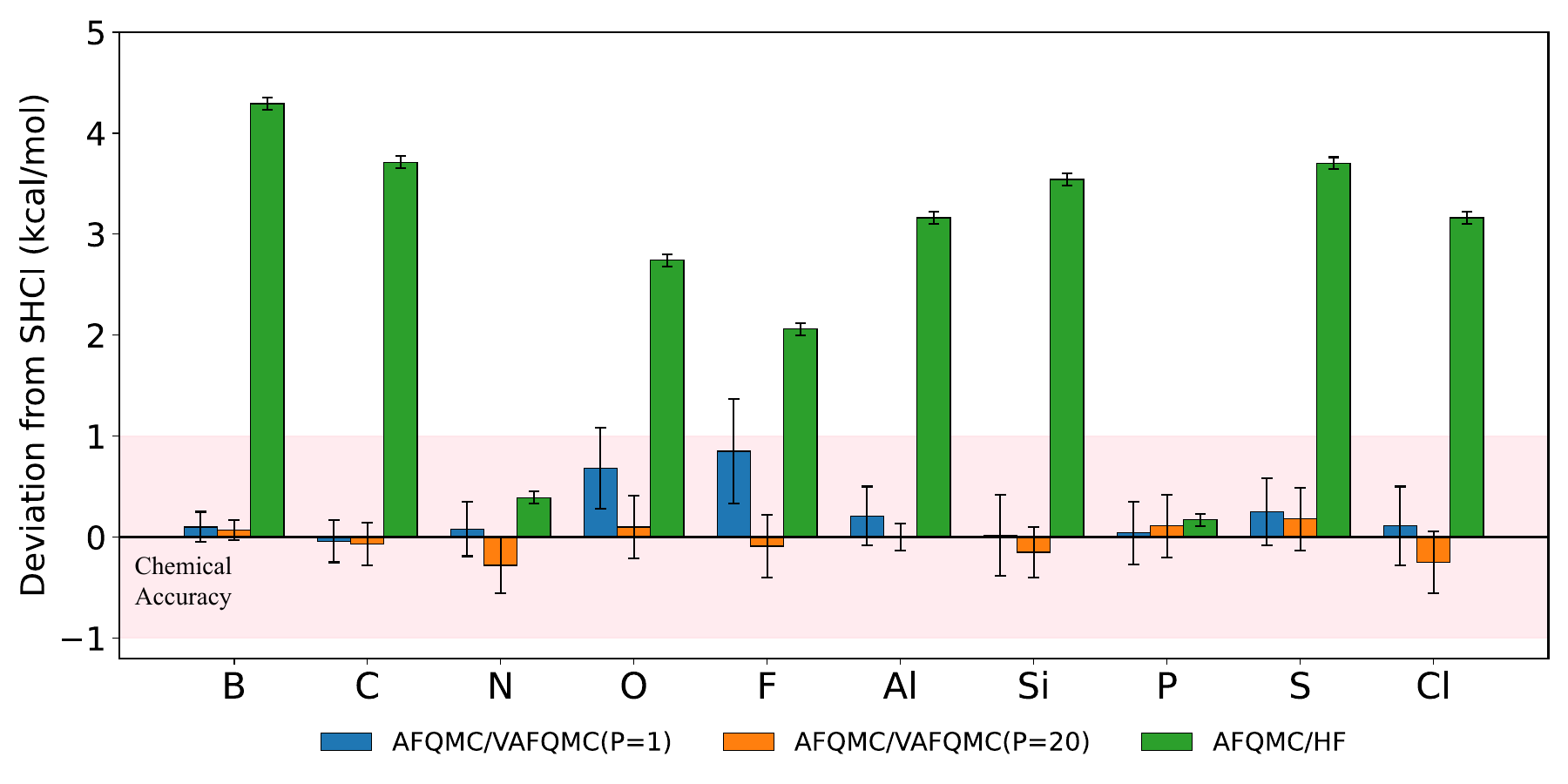}
    \caption{%
    \textbf{Deviations (in kcal/mol) from SHCI reference energies for different TWFs.} The green bars represent AFQMC calculations using Hartree--Fock TWFs (AFQMC/HF), with ROHF used for open-shell atoms; the blue and orange bars correspond to AFQMC with VAF TWFs (AFQMC/VAF) using different numbers of sampled paths per walker, $P$.
    The blue symbols use $P=1$, i.e., only
    a single dynamic determinant tethered to each walker to sample the TWF.
    All AFQMC/VAF results fall within chemical accuracy. The SHCI reference and AFQMC/HF data are taken from Ref.~\cite{joonho_twenty}. All calculations were performed in the aug-cc-pVTZ basis set.
    }
    \label{fig:atoms}
\end{figure}

To demonstrate the basic framework and effectiveness of AFQMC/VAF, we first examine the total energies of small atoms from the W4-11 dataset \cite{w4-11}. Previous studies \cite{joonho_twenty} reported that AFQMC with
Hartree--Fock TWFs (AFQMC/HF), with ROHF used for open-shell atoms, exhibits sizable constraint bias for systems with nonzero angular momentum, and achieving chemical accuracy in such cases typically requires hundreds of determinants.

In Fig.~\ref{fig:atoms}, we
 show the
accuracy of AFQMC/VAF in the W4-11 dataset, using a small number of sampled paths per walker, $P$. Notably, even one sampled path per walker ($P=1$), analogous to a dynamically updated single-determinant TWF, is sufficient to attain chemical accuracy.
Throughout all tested cases in the W4-11 dataset, computed total energies agree with the reference SHCI values within chemical accuracy (1 kcal/mol), with no significant residual constraint bias observed at the accuracy tested here.

\subsection{Singlet--Triplet Gaps of the TS12 Set}
\label{sec:ts12}

Singlet--triplet gaps provide a stringent test of the balance between open-shell singlet and triplet states.
We compute the adiabatic singlet--triplet gaps of the TS12 set~\cite{ts12}, which has also been studied with AFQMC using different TWFs~\cite{joonho-st,afqmc_csf} and with neural-network QMC~\cite{spin_penalty,sa_lapnet}.
The set contains four atoms (C, O, Si, and S; $^1D$ versus $^3P$) and eight diatomics (NH, PH, NF, NO$^-$, O$_2$, PF, SO, and S$_2$; $a\,^1\Delta$ versus $X\,^3\Sigma^-$), each at its experimental equilibrium bond length.
The AFQMC/VAF calculations use aug-cc-pVTZ and aug-cc-pVQZ basis sets,
and extrapolate the correlation energy to the complete-basis-set limit with the two-point $X^{-3}$ formula.

In these calculations, we have employed spin-symmetry projection in the VAF as discussed in Sec.~\ref{ssec:method-spin-proj},
and an approach to design VAF TWFs that are more efficiently obtained as the system size increases~\cite{Xiao-etal-in-prep-active}, which was applied to reach large basis sets.
The Hamiltonian,
total energies, and revised experimental reference values in this section are detailed in Sec.~S6 of the Supporting Information.

\begin{table}[htbp]
\centering
\setlength{\tabcolsep}{4pt}
\begin{tabular}{lcc}
\hline
 & \multicolumn{2}{c}{RMSD (kcal/mol)} \\
Method & TS12 ref. & Revised ref. \\
\hline
AFQMC/VAF (this work) & 0.99 & 0.55 \\
AFQMC/cRHF~\cite{joonho-st} & 1.66 & 1.30 \\
AFQMC/UHF~\cite{joonho-st} & 3.13 & 3.45 \\
AFQMC/CSF-ROHF~\cite{afqmc_csf} & 3.92 & 4.22 \\
\hline
\end{tabular}
\caption{RMSD of singlet--triplet gaps over the 12 systems of the TS12 set, with respect to the original TS12 reference values~\cite{ts12} and to the revised reference values, which differ only for NF, SO, and S$_2$ (Table~S12). The literature RMSDs are computed from the published results~\cite{joonho-st,afqmc_csf}.}
\label{tab:ts12_rmsd}
\end{table}

Table~\ref{tab:ts12_rmsd} summarizes the RMSDs of the singlet--triplet gaps.
AFQMC/VAF gives an RMSD of 0.55~kcal/mol against the revised reference values and 0.99~kcal/mol against the original TS12 values, with all twelve gaps within chemical accuracy.
For comparison, the RMSDs are 1.30~kcal/mol for AFQMC/cRHF and 3.45 and 4.22~kcal/mol for AFQMC with UHF and CSF-ROHF TWFs, respectively.
Per-system deviations, reference-value revisions, and the detailed protocol are reported in Sec.~S6 of the Supporting Information.

\subsection{Application to Main-Group Molecules}
\begin{figure}[htbp]
    \centering
    \includegraphics[width=\linewidth]{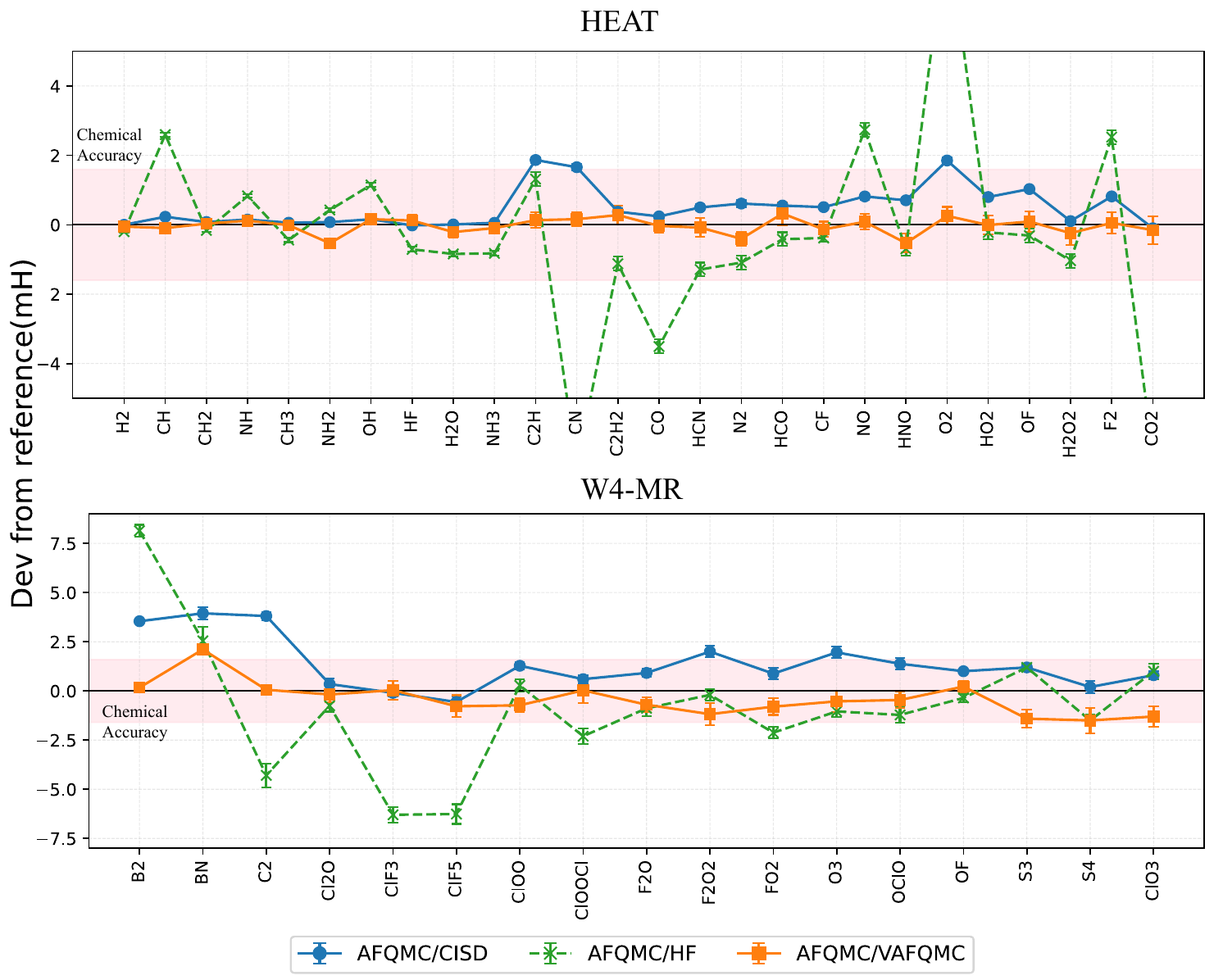}
    \caption{Deviation of the AFQMC total energies obtained using VAF, Hartree--Fock, and CISD TWFs across the HEAT and W4-MR benchmark molecules in the cc-pVDZ basis. For both datasets, the AFQMC/CISD results are taken from Ref.~\cite{afqmc_cisd}. For the HEAT dataset, the CCSDTQP reference values are from Ref.~\cite{HEAT_ref}, and the AFQMC/HF data are from Ref.~\cite{HEAT_HF}. For the W4-MR dataset, both the reference values and the AFQMC/HF data are taken from Ref.~\cite{afqmc_cisd}.}
    \label{fig:main_molecules}
\end{figure}

\begin{table}[htbp]
\centering
\resizebox{\columnwidth}{!}{%
\setlength{\tabcolsep}{3pt}
\begin{tabular}{lccccc}
\hline
Dataset & CCSD(T) & CCSDT & AFQMC/HF & AFQMC/CISD & AFQMC/VAF \\
\hline
HEAT   & 1.7 & -- & 2.84 & 0.75 & 0.22 \\
W4-MR  & 4.1 & 3.3 & 3.33 & 1.87 & 0.93 \\
\hline
\end{tabular}%
}
\caption{RMSD (mHa) of AFQMC energies using VAF TWFs, Hartree--Fock TWFs, and CISD TWFs across the HEAT and W4-MR datasets. The CCSD(T) and CCSDT RMSDs are taken from Ref.~\cite{afqmc_cisd}; the CCSDT result is available only for W4-MR in that work.
}
\label{tab:main_molecules_rmsd}
\end{table}

To investigate the performance of AFQMC/VAF in more realistic molecules, we evaluate our approach using two established benchmarks, HEAT\cite{HEAT} and the strongly multi-reference W4-MR subset\cite{W4}, both of which present stringent tests for many-body electronic-structure methods. The HEAT dataset consists mainly of first-row species with relatively mild multi-reference character, whereas the W4-MR dataset was explicitly designed to contain systems dominated by strong static correlation that require a high-level multi-reference representation. Together, these datasets provide consistent and widely adopted reference data for assessing correlated wave-function methods. For comparison, we include AFQMC calculations using Hartree--Fock TWFs (AFQMC/HF)~\cite{HEAT_HF} and CISD-based TWFs (AFQMC/CISD)~\cite{afqmc_cisd}. AFQMC/HF provides the simplest baseline, while AFQMC/CISD represents a recent high-level AFQMC benchmark. These baselines place the accuracy of the variationally optimized VAF TWF in context. All VAFQMC optimizations and AFQMC/VAF calculations for the HEAT and W4-MR benchmarks use a uniform set of parameters across all species, so that the method is assessed under a common protocol rather than through system-dependent tuning. The literature HF and CISD baseline values are shown as reported in the cited references; this comparison concerns final AFQMC accuracy under the stated basis and frozen-core choices, without a cost-normalized comparison of TWF generation. To remain consistent with Ref.~\cite{afqmc_cisd}, we freeze the He core for second-row atoms and the Ne core for third-row atoms in all calculations.

Figure~\ref{fig:main_molecules} compares the molecule-resolved energy deviations for
individual molecules, while Table~\ref{tab:main_molecules_rmsd} summarizes the
overall accuracy.  For HEAT, the AFQMC/VAF deviations lie close to
zero. AFQMC/HF and AFQMC/CISD exhibit relatively large errors for several species. The HEAT RMSD decreases from $2.84$~mHa with HF TWFs to
$0.75$~mHa with CISD TWFs and $0.22$~mHa with VAF TWFs.  The more
challenging W4-MR dataset shows a similar overall improvement: AFQMC/VAF
reduces the RMSD to $0.93$~mHa, compared with $3.33$~mHa for AFQMC/HF and
$1.87$~mHa for AFQMC/CISD.  The molecule-resolved results show substantial
reductions in the large errors associated with HF TWFs for B$_2$, C$_2$, ClF$_3$, and
ClF$_5$, as well as in the errors associated with CISD TWFs for B$_2$ and C$_2$.
Nevertheless, the errors for both AFQMC/CISD and AFQMC/VAF are larger than in HEAT. With AFQMC/VAF, BN, S$_3$, S$_4$, and ClO$_3$ show larger deviations, but all W4-MR results are within chemical accuracy except
BN, which is slightly outside.
Overall, the lower RMSDs in both datasets demonstrate
that VAF TWFs improve AFQMC accuracy across diverse chemical
environments with the AFQMC/VAF protocol held fixed, without molecule-specific
parameter tuning.

\subsection{Application to the Fe$_2$S$_2$ Active-Space Model}
\label{sec:fe2s2_results}

Recently, the oxidized dimer $[\mathrm{Fe}_2\mathrm{S}_2(\mathrm{SCH}_3)_4]^{2-}$ has drawn considerable interest.
Two Fe(III) high-spin $d^5$ centers are coupled antiferromagnetically through the bridging sulfur orbitals, giving a singlet ground state.
Several models derived from it have emerged as benchmark
systems for strongly correlated electronic structure~\cite{fe_s_spmps_2017,fe_s_casci_2025,fe_s_sqd_afqmc_2025,fe_s_broken_symmetry,fe_s_uhf_trials}.
A study implementing a sequence of coupled-cluster TWFs approximately in AFQMC has recently been performed~\cite{fe_s_broken_symmetry}, which showed uneven results and raised questions on the viability of AFQMC for treating this type of correlated system.
Here we show that AFQMC/VAF accurately describes this system, using a single-layer VAF trial wave function that is formally at the level of CCSD (but
is variationally superior).
We analyze the nuances between the coupled cluster energy and the variational
energy of the CC wave function. Our results suggest that further work is needed
to disentangle the effect of approximate implementations of higher-order CC wave functions.

\begin{figure*}[!htbp]
    \centering
    \begin{minipage}[b]{0.49\linewidth}
        \centering
        \includegraphics[width=\linewidth]{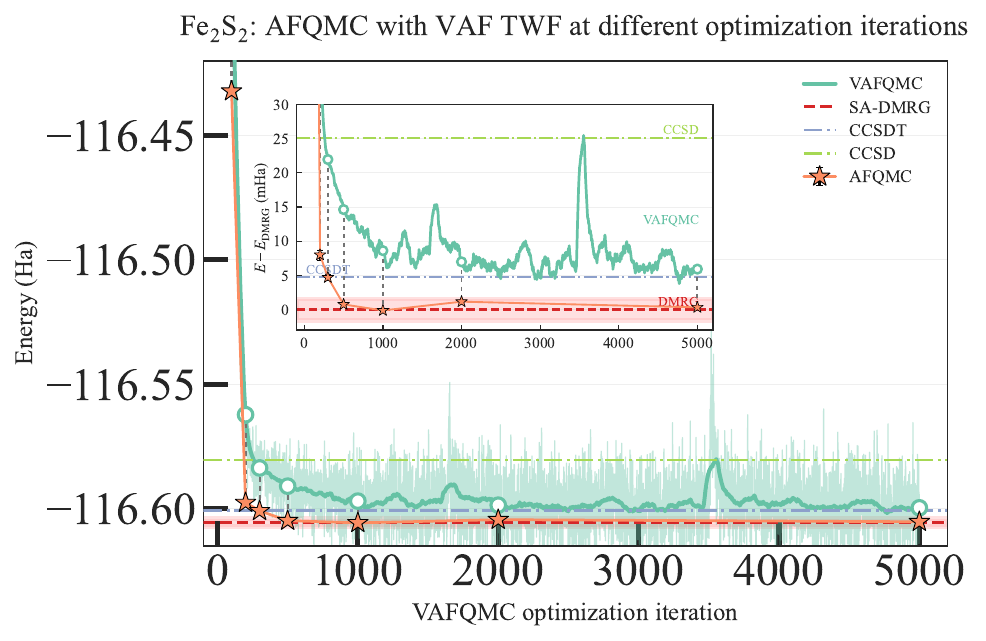}\\[-1mm]
        \textbf{(a)}
    \end{minipage}\hfill
    \begin{minipage}[b]{0.49\linewidth}
        \centering
        \includegraphics[width=\linewidth]{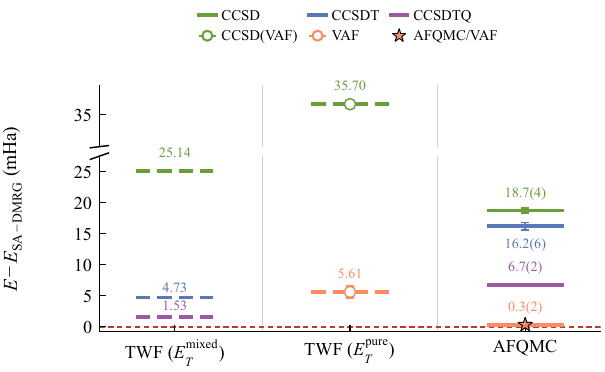}\\[-1mm]
        \textbf{(b)}
    \end{minipage}
    \caption{
    VAF optimization and corresponding AFQMC/VAF results for the Fe$_2$S$_2$ 30-electron, 20-orbital active-space model.
    \textbf{(a)} VAF variational energy along the optimization trajectory. Open circles mark selected VAF TWFs and orange stars mark the corresponding AFQMC energies. The inset shows a zoom-in view of the deviations from the reference (SA-DMRG), with a dashed background specifying the chemical-accuracy window of $\pm1$~kcal/mol ($\pm1.6$~mHa).
    \textbf{(b)} Deviations from the reference.
   The left column shows CCSD, CCSDT, and CCSDTQ energies; the middle column
   shows the true variational energy of the CCSD wave function, computed by the formalism described in Sec.~\ref{ssec:method-overview}, and the variational energy of our VAF;
    the right column shows the AFQMC results using all the different TWFs, in matching colors.
All TWF energies in the left and middle columns are drawn with dashed lines:
AFQMC energies are quoted as value(statistical error), where the parentheses apply to the last displayed digits.
Detailed data are available in Table~S1 of the Supporting Information.
    The CCSD, CCSDT, CCSDTQ, and corresponding AFQMC energies and SA-DMRG reference
    are taken from Ref.~\cite{fe_s_broken_symmetry}.
    }
    \label{fig:fe2s2_stepscan}
\end{figure*}

We study the
30-electron, 20-orbital active-space model containing the Fe $3d$ and bridging-S $3p$ orbitals. The active-space Hamiltonian was introduced in Ref.~\cite{fe_s_spmps_2017} and used for the AFQMC comparison in Ref.~\cite{fe_s_broken_symmetry}.
Figure~\ref{fig:fe2s2_stepscan}(a) follows the
VAFQMC calculation through optimization iteration 5000
and
also shows the results of AFQMC/VAF using
selected intermediate checkpoints
from the resulting VAF TWFs
in AFQMC calculations. All AFQMC points in this panel use one fixed protocol: $P=150$, $\Delta\tau=0.005$; only the VAF TWF is varied. (The separate $P$ and $\Delta\tau$ convergence study in Fig.~\ref{fig:fe2s2_p_convergence} employs a VAF TWF optimized through optimization iteration 10000.)

The VAF converges to a quality that is $5.61$\,mHa above the reference value. Interestingly, AFQMC/VAF reaches the reference value of SA-DMRG to within chemical accuracy before the VAF is fully converged, when VAFQMC is still about $15$\,mHa above. Beyond this point, while there are significant fluctuations in the VAF optimization and some oscillations in the corresponding AFQMC/VAF, the results from the latter remain well within chemical accuracy of SA-DMRG. There is no indication of non-monotonic behavior besides statistical fluctuations.

Figure~\ref{fig:fe2s2_stepscan}(b) compares
the different TWFs and the corresponding AFQMC results, using the results  from
this work and from Ref.~\cite{fe_s_broken_symmetry}.
We have listed the
coupled-cluster energy in the left column. These are to be distinguished from the variational energy of the corresponding CC wave function, $\langle \Psi_{\rm CC}|\hat H|\Psi_{\rm CC}\rangle/\langle \Psi_{\rm CC}|\Psi_{\rm CC}\rangle$, which is in general not available. In the case of CCSD, however, we can evaluate it using Monte Carlo sampling, with the same machinery outlined for VAF in Sec.~\ref{ssec:method-overview}~\cite{vcc}. The result is shown in the middle column. (We can also evaluate the standard CCSD energy by the same approach, obtaining
$-116.58045(1)$\,Ha, in agreement with the literature value, validating our Monte Carlo sampling.)
We see that the variational energy of CCSD is about $10$\,mHa higher than the CCSD energy in this case. The large discrepancies between the coupled cluster energy and the corresponding variational energy of the CC TWF make comparison
between the former and the resulting AFQMC energy ambiguous.
We note that the VAF energy, which is the result of a full variational optimization of singles and doubles, is much lower than variational CCSD. Indeed it is within about $1$\,mHa of CCSDT. The corresponding AFQMC/VAF is essentially exact, while AFQMC/CCSDT surprisingly shows an error of $\sim 16$\,mHa.
In the future it will be valuable to estimate the true variational energy of the CCSDT wave function and understand better the extent of the approximate truncation in implementing the CC TWFs~\cite{afqmc_cc_trial}.

Having established the energy accuracy, we next examine the spin structure of the VAF TWFs and the corresponding AFQMC ground state.
We consider two forms of VAF TWFs: a single-reference form that breaks spin symmetry, and a mirror-symmetrized multi-reference form that removes local spin polarization without enforcing full spin purity.
At the mean-field level, the antiferromagnetic singlet is represented by two degenerate, spin-mirror broken-symmetry UHF solutions. Single-reference VAFQMC optimization spontaneously breaks spin symmetry and selects only one of them, even when initialized from RHF. The resulting VAF TWF can therefore have a (correctly) vanishing total spin projection,
$\langle\hat{S}_{z}\rangle=0$,
but break spin symmetry
with $\langle\hat{S}^2\rangle\ne 0$.

To remove local spin polarization, we construct a multi-reference VAF with a combination of two broken-symmetry UHF determinants,
by initializing with:
\begin{equation}
    |\tilde{\Psi}_I\rangle=\frac{1}{\sqrt{2}}\left(|\phi_{\rm UHF}
    \rangle+\hat F(\uparrow\leftrightarrow\downarrow)\,|\phi_{\rm UHF}%
    \rangle\right).
    \label{eq:fe2s2_mirror_VAF}
\end{equation}
The VAFQMC ansatz and Hamiltonian are spin-independent and therefore commute with $\hat F$.
We use the same paired structure in AFQMC walkers by taking each walker as one multi-reference bundle,
\begin{equation}
    |\phi_k\rangle \Rightarrow\frac{1}{\sqrt{2}}\left(|\phi_{k}%
    \rangle+\hat F(\uparrow\leftrightarrow\downarrow)\,|\phi_{k}%
    \rangle\right).
    \label{eq:fe2s2_mirror_walker}
\end{equation}
(This symmetrization of the walker is performed when the initial population is sampled from the VAF wave function.)

\begin{figure}[!t]
    \centering
    \includegraphics[width=\linewidth]{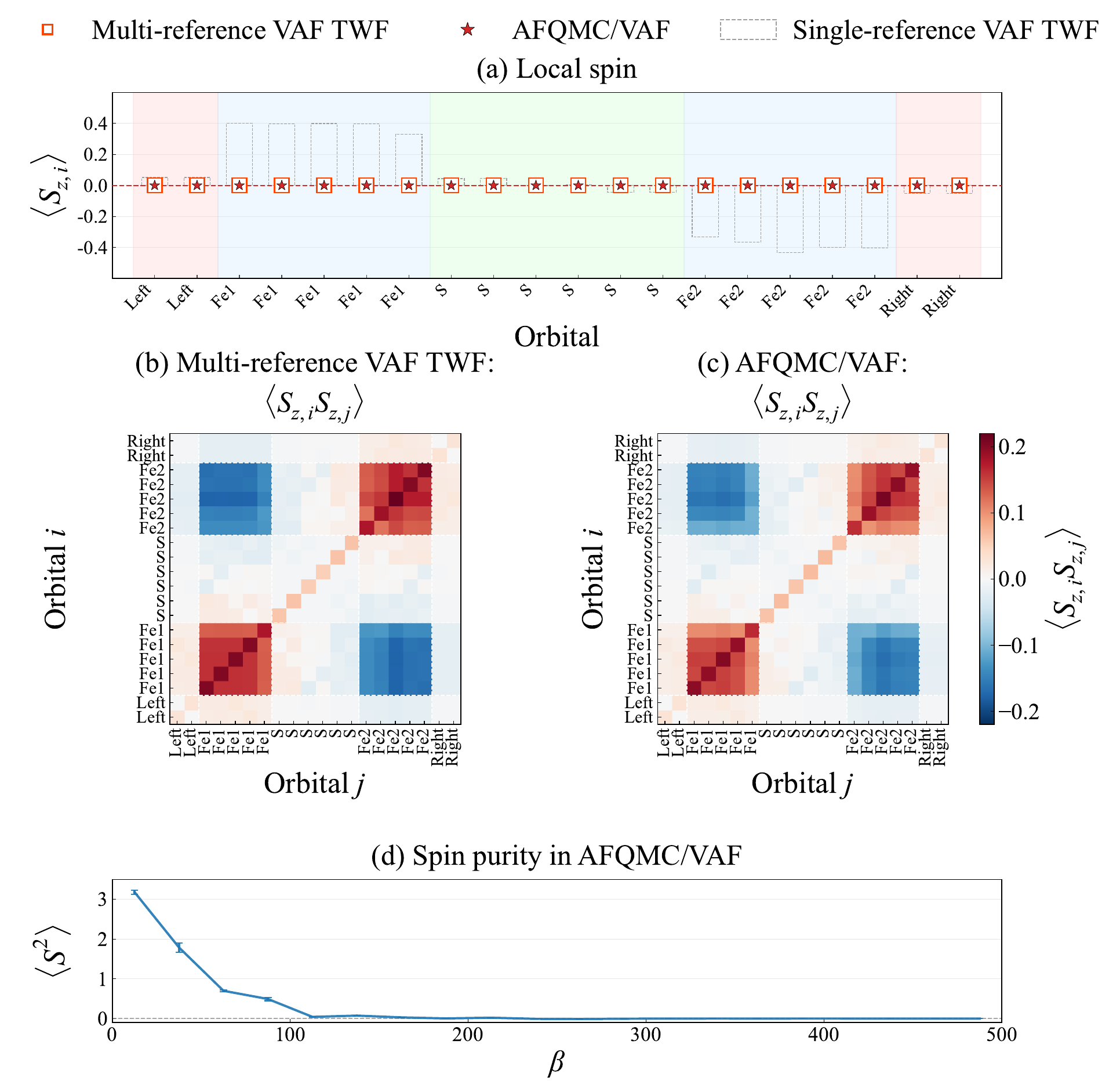}
    \caption{
    Spin structure of the multi-reference VAF TWF and AFQMC/VAF for Fe$_2$S$_2$ 30-electron, 20-orbital active-space model.
    (a) Orbital-resolved local spin $\langle\hat S_{z,i}\rangle$. The multi-reference VAF TWF and AFQMC/VAF values vanish on every orbital; gray dashed bars denote the spontaneously broken local spin of the single-reference VAF TWF optimized from an RHF initial state.
    (b) Orbital-resolved spin-spin correlations $\langle\hat S_{z,i}\hat S_{z,j}\rangle$ of the multi-reference VAF TWF. (c) Orbital-resolved spin-spin correlations obtained from AFQMC with the multi-reference VAF TWF. Panels (b) and (c) use the same color scale.
    (d) $\langle\hat S^2\rangle$ in AFQMC/VAF with the multi-reference VAF TWF as a function of projection imaginary time $\beta$. The TWF is not spin-pure at $\beta=0$; AFQMC projection approaches $\langle\hat S^2\rangle\approx 5\times10^{-5}$, consistent with a spin-pure singlet.
    }
    \label{fig:fe2s2_multiref_spin}
\end{figure}

Figure~\ref{fig:fe2s2_multiref_spin} summarizes the resulting spin structure.
The single-reference VAF wave function breaks spin symmetry, and creates an antiferromagnetic pattern on the two Fe atoms, as
Panel~(a) shows. On the other hand, the multi-reference VAF TWF and the corresponding AFQMC/VAF have no local spin polarization,
and the local spin moments vanish on every orbital.
Panels~(b) and~(c) show that the orbital-resolved $\langle\hat S_{z,i}\hat S_{z,j}\rangle$ correlations
($i$ and $j$ here denote orbital indices)
retain the same
antiferromagnetic pattern between the two Fe atoms in the VAF  and AFQMC ground state,
with AFQMC/VAF enhancing the antiferromagnetic correlation slightly over the VAF values.
Panel (d) shows the $\langle \hat S^2\rangle$ value
during AFQMC projection using the multi-reference VAF TWF. Note that the TWF is not spin-pure, as given by the $\langle \hat S^2\rangle$ value at $\beta=0$. This is because the simple symmetrization construction in Eq.~(\ref{eq:fe2s2_mirror_VAF}) does not restore full spin symmetry. With AFQMC projection, the
$\langle \hat S^2\rangle$
decreases from $\sim 3.2$ to $\sim 0$, yielding a spin-pure singlet after AFQMC projection.

Thus, removing the one-point spin polarization does not suppress the two-point spin correlations that characterize the singlet in AFQMC. To quantify the magnetic coupling between the two Fe centers, we evaluate
\begingroup
\begin{equation}
    C_{\mathrm{FeFe}}
    =\left\langle\hat{\mathbf S}_{\mathrm{Fe1}}\cdot\hat{\mathbf S}_{\mathrm{Fe2}}\right\rangle
    =\sum_{a=x,y,z}\sum_{i\in\mathrm{Fe1}}\sum_{j\in\mathrm{Fe2}}
    \left\langle\hat S_{a,i}\hat S_{a,j}\right\rangle ,
    \label{eq:fe2s2_spin_correlation}
\end{equation}
\endgroup
where the sums run over the five $d$ orbitals of each Fe center. We obtain $C_{\mathrm{FeFe}}=-3.928(6)$ for the multi-reference VAF TWF. Using the mixed estimator, we obtain $C_{\mathrm{FeFe}}=-4.952(7)$ for AFQMC/VAF. The negative sign reflects the antiferromagnetic coupling between the two Fe centers, and AFQMC reinforces this coupling relative to the VAF TWF. Writing $C_{\mathrm{FeFe}}=\sum_{a=x,y,z}C_{\mathrm{FeFe}}^{aa}$, the multi-reference TWF is dominated by the collinear $zz$ component because the two spin-mirror UHF references select a quantization axis, while the transverse components are small. AFQMC projection strengthens the $xx$ and $yy$ correlations and only weakly reduces the $zz$ correlation; the gain in the two transverse components outweighs the small reduction in $zz$ and increases the magnitude of $C_{\mathrm{FeFe}}$. The component-resolved values and their convergence with projection time are reported in Sec.~S2 and Fig.~S1 of the Supporting Information.

\section{Summary and Discussion}
\label{sec:summary}
We have examined the convergence and accuracy of AFQMC/VAF across atoms,
molecules, singlet--triplet gaps, and a strongly correlated active-space model.
The benchmarks show
improved accuracy relative to conventional trial wave functions and provide
numerical evidence of size consistency and size extensivity at the converged
sampling levels used here.
We also proposed a simple and efficient way to include symmetry projection in
VAF, providing variationally optimized, symmetry-preserving TWFs, which are incorporated into the AFQMC/VAF framework.
AFQMC/VAF with spin symmetry projection reproduces all twelve singlet--triplet gaps of the TS12 set to within chemical accuracy.
 This work also analyzes several key aspects of the algorithm and identifies
the regimes in which convergence requires particularly careful sampling.
Together, these results
show that AFQMC/VAF, building upon the developments of AFQMC, is an
approach towards systematically accurate calculations in molecular systems.

With a broader range of correlated TWFs now accessible through stochastic
sampling, a next step is to explore the optimal ansatz design according to the
problem of interest. For example, the multi-reference VAF TWF used here for Fe$_2$S$_2$ removes local spin polarization while retaining the intersite spin correlations of the singlet state, and the subsequent AFQMC projection yields a spin-pure singlet.  Broader multi-reference applications of VAFQMC are therefore straightforward to implement within the stochastic sampling framework and can further improve the behavior of AFQMC/VAF in multi-reference systems.  Another direction is to simplify the variational ansatz and minimize
the cost of optimizing, sampling, and evaluating the TWF, for example
by removing components that have little effect on the following AFQMC
calculations.
 Given the shared framework between VAFQMC and AFQMC, many developments in the latter and other quantum-chemistry methods to lower scaling in
different parts of the algorithm can be imported
into the former.

These developments suggest that AFQMC with stochastically sampled constraints can help further studies of larger and more complex correlated systems.
The idea of coupling two sampled wave functions has come up in several different contexts \cite{bilinear-ZhangKalos1993,constraint_release} in projector quantum Monte Carlo methods. The study and analysis presented here can also be useful in other approaches that do not
involve AFQMC or constrained path or phaseless approximations.

\section*{Data Availability Statement}
Methods and equations are provided in Sec.~S1 of the Supporting Information, and default computational settings are provided in Sec.~S3 (Table~S2). Unless otherwise stated, all VAFQMC and AFQMC calculations use those defaults; system-specific and benchmark-specific deviations are reported in the corresponding calculation sections. The AFQMC/VAF implementation and input protocols follow Refs.~\cite{stochastic_trial,vafqmc_yixiao}. Benchmark energies and diagnostics are tabulated in Secs.~S2 and S4--S6 (Tables~S1, S3--S5, S10, and S11). Additional processed data are available from the corresponding authors upon reasonable request.

\section*{Supporting Information}
Supplementary methods and equations for the stochastic TWF representation are given in Sec.~S1; the Fe$_2$S$_2$ model, benchmark energies, and spin correlations are presented in Sec.~S2; the default VAFQMC and AFQMC hyperparameters are listed in Sec.~S3; the tabulated VAFQMC and AFQMC/VAF energies for the atoms, HEAT molecules, and W4-MR molecules are provided in Secs.~S4 and S5; and the computational details, total energies, revised experimental reference values, and comparison data for the TS12 singlet--triplet gaps are given in Sec.~S6 (PDF).

\section*{Acknowledgments}
We (Z.L., Z.G., and Z.-Y.X.)
thank the Center for Computational Quantum Physics (CCQ) for support and hospitality. We also thank Zhendong Li and Yunzhi Li for thoughtful discussions.
Computing was carried out at the computational facilities at the Flatiron Institute. The Flatiron Institute is a division of the Simons Foundation. Part of the computing was also carried out with the support of the Institute of Physics, Chinese Academy of Sciences.

\bibliography{citations}%

\end{document}